\documentclass[aps,prl,reprint,superscriptaddress,amsmath,amssymb]{revtex4-2}
\usepackage{graphicx}
\graphicspath{{./}}
\usepackage{booktabs}
\usepackage{xcolor}
\usepackage[colorlinks=true,allcolors=blue]{hyperref}

\newcommand{\bk}{\mathbf{k}}
\newcommand{\hb}{H_2^{\mathrm{band}}}

\begin{document}

\title{The Kolmogorov--Zakharov spectrum of gravity waves}

\author{Sergey Dyachenko}
\affiliation{Department of Mathematics, University at Buffalo, State University of New York, Buffalo, New York 14260, USA}

\date{November 28, 2026}

\begin{abstract}
A gravity-wave cascade can approach the weak-turbulence spectrum even as the surface grows steeper.
We drive it with a band of long waves held at fixed amplitudes, with diffusing phases: the cascade sets
the flux, and no condensate can form. Keeping this forcing, we initialize each finer grid from the steady
state on the grid below it. The spectral bend retreats to shorter waves as the grid is refined. At fixed
wavenumber, the spectrum approaches the Kolmogorov--Zakharov form, and the extrapolated amplitude comes
close to the kinetic-theory value. The $k^{-4}$ law
explains why the surface keeps steepening. Each successive octave carries less energy and contributes
more to the mean-square slope. On the finest grid, the two most strongly forced runs develop a
short-wave instability before settling. In the event we examine, linear propagation alone pinpoints
the focus where the truncated model fails.
\end{abstract}

\maketitle

Weak turbulence of deep-water gravity waves carries energy to small scales in the
Kolmogorov--Zakharov (KZ) spectrum of the wave action, $n_k = CP^{1/3}k^{-4}$, with $P$ the energy
flux~\cite{ZF1966,ZLF1992,Nazarenko2011,NewellRumpf2011}. Simulations of the dynamical equations have
reproduced the exponent approximately since the early
2000s~\cite{Tanaka2001,Onorato2002,DKZ2003,DKZ2004,Yokoyama2004}. Two things are missing. First, the
simulated spectra are usually steeper, $k^{-4.2}$ to $k^{-4.5}$, and the steepening has been ascribed to
whitecapping~\cite{KorotkevichZakharov2015} or a condensate~\cite{Korotkevich2008,Korotkevich2012}, and
related to the finite box~\cite{ZhangPan2022}. Second, the constant $C$ is known from the collision integral,
$0.20$--$0.22$~\cite{GZ2017,Zakharov2010PS}, from kinetic-equation runs, $0.21$~\cite{BZ2017}, and from the
laboratory~\cite{Deike2015}. Direct simulations have tested the $P^{1/3}$ scaling of the
level~\cite{ZhangPan2022}, but to our knowledge none has reported the flux-normalized constant itself. Both need a state
converged in resolution. Spectra on several grids and at several forcing levels have been
compared~\cite{DKZ2004}, but we know of no study that tracks the same physical band through successive
stationary states. Such a test also has a built-in end. The mean-square slope of a $k^{-4}$ spectrum grows
as the square root of its upper wavenumber, so a long enough KZ range is too steep for weak turbulence, and
the waves break~\cite{BNN2001,NewellZakharov2008}.

We force the waves differently from earlier simulations. Instead of adding a random
pumping~\cite{DKZ2004,Korotkevich2008,Korotkevich2012,KorotkevichZakharov2015,ZhangPan2022}, we hold the
amplitudes of a band of long waves fixed and let their phases diffuse. The cascade then sets the flux, which we
measure, and no wave longer than the band is ever excited, so a condensate, one of the proposed causes of
steepening~\cite{Korotkevich2008,Korotkevich2012}, is absent by construction. Keeping this band fixed, we follow the cascade from $256^2$ to $4096^2$
and move the short-wave sink outward. The local exponent approaches $-4$ at fixed wavenumber, and the spectral
level approaches a steady value. At the same time, each new octave contributes more to the
mean-square slope than the octave before it. The two most strongly forced runs fail on the finest grid.

\paragraph{Model.} We integrate the equations for the surface elevation $\eta$ and the surface
velocity potential $\psi$ evaluated at the free surface in a square $2\pi$-periodic domain with
$g=1$. These equations evolve the phases of the waves as well as their amplitudes, so the same model can
track the cascade and locate individual focal events. The two are canonical variables,
$\dot\eta = \delta H/\delta\psi$ and $\dot\psi = -\delta H/\delta\eta$, and we retain the inviscid deep-water
Hamiltonian through fourth order in the wave amplitude~\cite{Zakharov1968,DKZ2004}:
\begin{equation}
\begin{aligned}
H &= H_2 + H_3 + H_4,\\
H_2 &= \tfrac12\textstyle\int(g\eta^2 + \psi\hat k\psi)\,d^2r,\\
H_3 &= \tfrac12\textstyle\int\eta\,[|\nabla\psi|^2 - (\hat k\psi)^2]\,d^2r,\\
H_4 &= \tfrac12\textstyle\int\eta(\hat k\psi)[\hat k(\eta\hat k\psi) + \eta\nabla^2\psi]\,d^2r,
\end{aligned}
\label{eq:H}
\end{equation}
and $\hat k = (-\nabla^2)^{1/2}$. $H_2$ gives linear propagation, and $H_3$ and $H_4$ give the nonlinear
coupling. In the normal variable
\begin{equation}
a_\bk = \Bigl(\frac{g}{2\omega_k}\Bigr)^{1/2}\eta_\bk + i\Bigl(\frac{k}{2\omega_k}\Bigr)^{1/2}\psi_\bk,
\qquad \omega_k = \sqrt{gk},
\label{eq:a}
\end{equation}
$H_2 = \sum_\bk\omega_k|a_\bk|^2$, and the equations take the form
\begin{equation}
\begin{gathered}
i\dot a_\bk = \omega_ka_\bk + \mathcal{N}_\bk - i\gamma_ka_\bk,\\
\mathcal{N}_\bk = \frac{\delta(H_3 + H_4)}{\delta a_\bk^*}.
\end{gathered}
\label{eq:dyn}
\end{equation}
The only sink is a ramp damping of the short waves, $\gamma_k = [(k - k_s)/(k_* - k_s)]^2$ for
$k > k_s = 0.8k_*$, where $k_* = N/4$ is the dealiasing cutoff. We write $n_\bk$ for the time average of
$|a_\bk|^2$ per unit area and $n_k$ for its mean over unit shells. We use
ETDRK4~\cite{CoxMatthews2002,KassamTrefethen2005} with $dt = 51.2/N$. The integrator advances the
linear terms of Eq.~\eqref{eq:dyn} exactly and evaluates $\mathcal{N}_\bk$ pseudospectrally.

\begin{figure*}[t]
\includegraphics{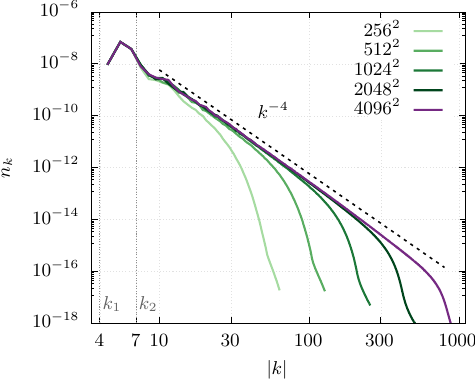}\hfill
\includegraphics{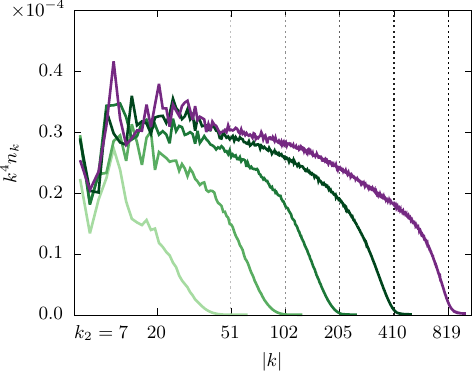}
\caption{The ladder at $\hb = 4\times10^{-4}$, $256^2$ to $4096^2$, each rung averaged over its acceptance window.
Left: spectra $n_k$, each shown up to its $k_*$; dotted: the forcing band's edges $k_1$ and $k_2$. Right: compensated
spectra $k^4n_k$, colors as on the left; dashed: where the damping starts, $k_s$, at each grid.}
\label{fig:nk}
\end{figure*}

\paragraph{Forcing.} For $|\bk| < k_2$, with $k_2 = 7$, we drop $\mathcal{N}_\bk$ and let the phases diffuse,
replacing Eq.~\eqref{eq:dyn} with
\begin{equation}
\begin{gathered}
i\dot a_\bk = [\omega_k + \xi_\bk(t)]\,a_\bk,\\
\langle a_\bk(t)a_{\bk'}^*(t')\rangle = |a_\bk|^2e^{-i\omega_k(t - t') - \gamma_\varphi|t - t'|}\,\delta_{\bk\bk'},
\end{gathered}
\label{eq:band}
\end{equation}
with $\xi_\bk$ real white noise and $\gamma_\varphi = 10^{-3}$. The band starts from
\begin{equation}
a_\bk(0) = A(k - k_1)(k_2 - k)\,e^{i\theta_\bk},\quad k_1 < |\bk| < k_2,
\label{eq:ic}
\end{equation}
with $k_1 = 4$ and independent, uniformly random phases $\theta_\bk$, and $a_\bk = 0$ for $|\bk|\le k_1$.
Equation~\eqref{eq:band} preserves the moduli, $|a_\bk(t)|$, in the band and the modes below it, which stay at
zero and never enter, so there is no inverse cascade and no condensate. The band's part of $H_2$,
\begin{equation}
\hb = \sum_{k_1<|\bk|<k_2}\omega_k|a_\bk|^2,
\label{eq:hb}
\end{equation}
is therefore a constant that sets $A$, and is the forcing strength of a run. Each band mode has a Lorentzian line of half-width $\gamma_\varphi$ about $\omega_k$. In the solver the noise is a kick after every step, $a_\bk\to a_\bk e^{i\Delta\phi_\bk}$ with
$\Delta\phi_\bk = 2(\gamma_\varphi dt)^{1/2}\cos\vartheta_\bk$ and $\vartheta_\bk$ uniform. The band is a fixed
occupation that the free modes, $|\bk|\ge k_2$, draw on and return to. It differs from the additive pumping
$f_ke^{i\phi_\bk(t)}$ of Refs.~\cite{DKZ2004,Korotkevich2008,Korotkevich2012,KorotkevichZakharov2015,ZhangPan2022},
which has the same parabolic profile $f_k$ and random phases but leaves the forced amplitudes free. Here
the moduli are fixed, so the band cannot condense, and the flux it supplies is set by the cascade rather than
imposed.
The line width lets the band feed the free modes through quasi-resonances; without the kicks, a band in a
$256^2$ test passed almost nothing on. Energy enters only through the band
and leaves only through the damping, which by Eq.~\eqref{eq:dyn} removes it at the rate
\begin{equation}
P = \sum_\bk 2\gamma_k\omega_kn_\bk
\label{eq:P}
\end{equation}
per unit area. In a steady state this is the energy flux of the cascade. The solver's direct flux diagnostic
agrees within a few percent (End Matter~B). The steepness $\varepsilon_g$ of a group $g = [k_a, k_b]$ of free modes is
the rms slope it carries,
\begin{equation}
\varepsilon_g^2 = \frac{1}{4\pi^2}\int\limits_{k_a}^{k_b}k^2|\eta_\bk|^2\,d^2k
= \langle|\nabla\eta_g|^2\rangle_\mathbf{r},
\label{eq:epsdef}
\end{equation}
with $\eta_g$ the spectral part of $\eta$ over the wavenumber range $g$ and $\langle\cdot\rangle_\mathbf{r}$ the
mean over the surface. Without a subscript, $\varepsilon$ is that of all free modes, $[k_2, k_*]$. For uncorrelated phases,
$\langle|\eta_\bk|^2\rangle/4\pi^2 = \tfrac12k^{1/2}(n_\bk + n_{-\bk})$, so that, averaged over time,
\begin{equation}
\varepsilon^2 = \int\limits_{k_2}^{k_*}k^{5/2}n_k\,d^2k = 2\pi\int\limits_{k_2}^{k_*}k^{7/2}n_k\,dk.
\label{eq:eps}
\end{equation}

\begin{figure*}[t]
\includegraphics{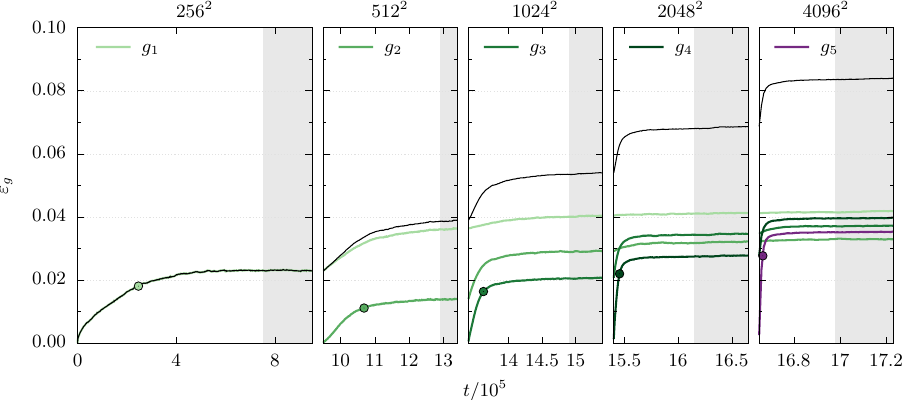}
\caption{The ladder of Fig.~\ref{fig:nk} at work: the steepness $\varepsilon_g$ of each
group of modes against time, one panel per rung, each rung started from the state of the rung below. The group
$g_n$, the range that the $n$th rung newly leaves undamped ($g_1$: $k_2$--$51$, $g_2$: $51$--$102$, $g_3$:
$102$--$204$, $g_4$: $204$--$409$, $g_5$: $409$--$819$), is keyed in that rung's panel, in its grid's color in
Fig.~\ref{fig:nk}. Black: $\sum_n g_n$, the free modes below $k_s$. Shaded: the acceptance windows. Circles: the relaxation
time $\tau$ of $g_n$ on the $n$th rung, $2.5\times10^5$, $1.2\times10^5$, $2.2\times10^4$, $5.5\times10^3$ and
$1.6\times10^3$ from $256^2$ to $4096^2$.}
\label{fig:groups}
\end{figure*}

\paragraph{The ladder of rungs.} A rung is a run on one grid carried to an accepted stationary state, and a ladder is a
sequence of rungs at a fixed band energy $\hb$ ($8\times10^{-5}$ to $10^{-3}$). The $256^2$ rung starts from
zero, and each higher rung from the accepted state of the rung below, so the inherited
spectrum can adjust while the newly resolved waves build up. We monitor the steepness
$\varepsilon_g$ of each group $g_n$, the wavenumbers that the $n$th rung newly leaves undamped
(Fig.~\ref{fig:groups}), and accept a rung once all groups have settled (End Matter~A). This keeps a slow drift at short wavelengths from being hidden in a single
average over the surface. Table~\ref{tab:rungs} lists the 31 accepted rungs.

\begin{table}[b]
\caption{Free-mode steepness $\varepsilon$ of the accepted rungs, averaged over their acceptance windows.}
\label{tab:rungs}
\begin{ruledtabular}
\begin{tabular}{llllll}
$\hb$ & \multicolumn{5}{c}{grid}\\
\cline{2-6}
$(10^{-4})$ & $256^2$ & $512^2$ & $1024^2$ & $2048^2$ & $4096^2$\\
\colrule
$10$ & $0.0360$ & $0.0548$ & $0.0745$ & $0.0930$ & break\\
$5$ & $0.0264$ & $0.0419$ & $0.0591$ & $0.0749$ & break\\
$4$ & $0.0230$ & $0.0387$ & $0.0538$ & $0.0684$ & $0.0839$\\
$3.2$ & $0.0211$ & $0.0375$ & $0.0515$ & $0.0657$ & $0.0805$\\
$2$ & $0.0168$ & $0.0310$ & $0.0440$ & $0.0561$ & $0.0689$\\
$1.2$ & $0.0134$ & $0.0261$ & $0.0380$ &  & \\
$1$ & $0.0123$ & $0.0247$ & $0.0355$ &  & \\
$0.8$ & $0.0112$ & $0.0229$ &  &  & \\
\end{tabular}
\end{ruledtabular}
\end{table}

\paragraph{Computational scale.} A stationary spectrum needs a long run even when it starts
from a settled coarser grid. One accepted $4096^2$ run took about $29$ hours from padding through
the verification window. It advanced $10.7$ million steps at about $9.7$ ms per step on eight
NVIDIA B200 GPUs across two nodes of Empire AI Beta, with the Fourier transforms distributed across the
GPUs (End Matter~E).

\begin{figure}[t]
\includegraphics{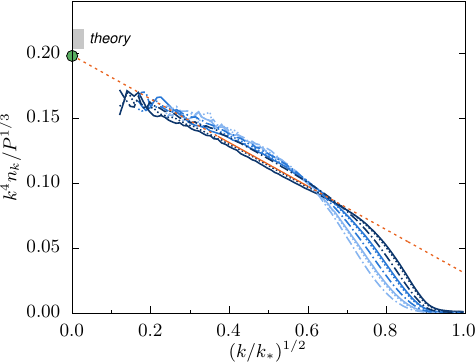}
\caption{The three ladders that reach $4096^2$, from $1024^2$, $|\bk|\ge14$: $k^4n_k/P^{1/3}$ against
$x = (k/k_*)^{1/2}$, with $P$ measured from the damping. Solid: $\hb = 4\times10^{-4}$; dotted:
$3.2\times10^{-4}$; dash-dotted: $2\times10^{-4}$; light to dark blue: $1024^2$, $2048^2$, $4096^2$. Below
$x = 0.32$ the curves are averaged over $\pm2$ shells. Orange: the straight line $C(1 - bx)$ fitted over
$0.37\le x\le0.60$ ($0.14\le k/k_*\le0.36$) to the three $4096^2$ rungs together, $C = 0.198$, $b = 0.85$; solid
there, dashed elsewhere. Green point at $x = 0$: the mean intercept over the windows of End Matter~C, $0.198$.
Grey bar: kinetic theory~\cite{GZ2017,Zakharov2010PS}.}
\label{fig:collapse}
\end{figure}

\begin{figure*}[t]
\includegraphics{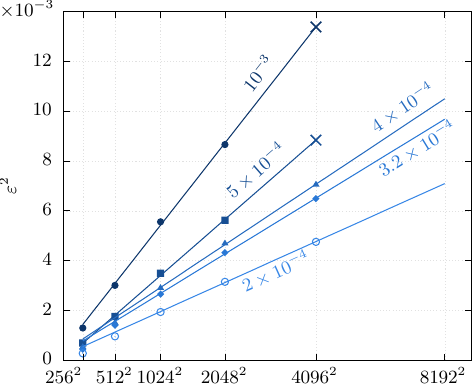}\hfill
\includegraphics{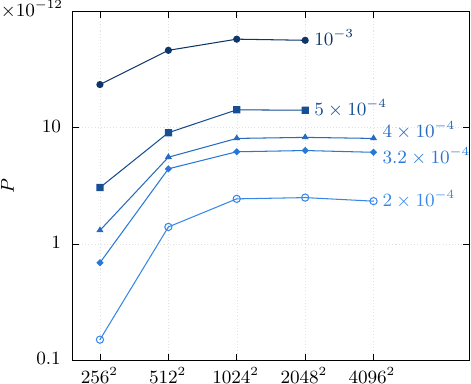}
\caption{The five ladders that reach $2048^2$, darker for a stronger band. Left: $\varepsilon^2$ of the accepted rungs
against the grid, placed at $N^{1/2}$. By Eq.~\eqref{eq:eps}, a $k^{-4}$ spectrum up to $k_*$ gives the straight line
$\varepsilon^2 = aN^{1/2} - B$. Lines: this law fitted to the top three rungs, drawn from $256^2$ to the next rung, each labeled with
its $\hb$ strength. $\times$: runs that fail before reaching a steady KZ spectrum, marked at the
extrapolated height of the fit. Right: the energy throughput of the inertial range, $P$, the rate at which the
damping removes energy, per unit area. On small grids the damping chokes the cascade, the more so the weaker the forcing; from
$1024^2$ on, $P$ changes by less than $7\%$.}
\label{fig:summary}
\end{figure*}

\paragraph{Convergence at fixed wavenumber.} Each refinement opens an octave at the short-wave end and leaves
the inherited spectrum nearly untouched (Fig.~\ref{fig:nk}). Figure~\ref{fig:groups}
watches the new octave fill in: its group climbs from zero to a saturation level, the group below it still gains a
little, and the groups nearer the forcing hardly notice. The spectrum settles from the long waves outward,
and each doubling brings another octave into agreement (End Matter~A). A single wavenumber tells the same
story. At $k = 80$ the local exponent goes from $-4.68$ at $1024^2$ to $-4.20$ at $2048^2$ and $-4.07$ at
$4096^2$ ($\hb = 4\times10^{-4}$), and the level $k^4n_k$ gains $25\%$ at the first doubling but only $6$--$7\%$ at
the second. The flux settles sooner still: from $1024^2$ on, the $P$ that the damping removes changes by less
than $7\%$ in every ladder. On coarser grids the damping sits so close to the forcing that it throttles the
cascade.

\paragraph{The departure from $k^{-4}$.} The bend below $k^{-4}$ does not stay put: it travels with the
cutoff (Fig.~\ref{fig:nk}, right). This invites measuring wavenumbers in units of $k_*$, and we write the
measured state as
\begin{equation}
n_k = P^{1/3}k^{-4}G(x),\quad x = (k/k_*)^{1/2},\quad G(0) = C.
\label{eq:G}
\end{equation}
Here $G$ is the shape of the compensated spectrum $k^4n_k/P^{1/3}$, and the KZ constant $C$ is its small-$x$
limit. In these variables the curves of the three ladders that reach $4096^2$, from $1024^2$ onward, nearly fall
on one another (Fig.~\ref{fig:collapse}). A fixed physical mode therefore slides toward the flat part of $G$
each time we refine, while a mode at a fixed fraction of the cutoff keeps its bend. Dividing by $P^{1/3}$ also
brings the forcing strengths together, to within a few percent, with the weaker forcing sitting slightly
higher. The overlap is not perfect: the collapsed curves still drift down by a few percent per doubling
(End Matter~A).

\begin{figure*}[t]
\includegraphics{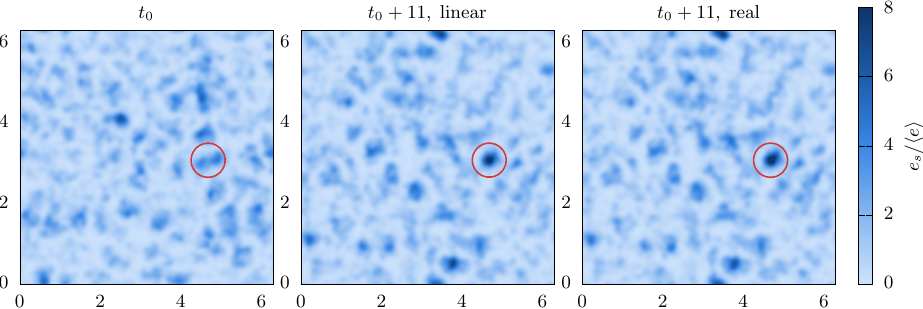}
\caption{The breaking site is a linear focal spot. Shown: $e_s/\langle e\rangle$, with
$e = \tfrac12[g\eta^2 + (|\nabla|^{1/2}\psi)^2]$ the local quadratic energy density, $e_s$ the same
smoothed, and $\langle e\rangle$ its mean; for the $4096^2$ rung at
$\hb = 10^{-3}$ at its padding $t_0$ (left), that state evolved $11$ time units with
the nonlinearity off (middle), and the run at $t_0 + 11$ (right; correlation with the middle $0.98$).
Circled: the breaking site ($t_0 + 11.31$).}
\label{fig:patches}
\end{figure*}

\paragraph{The KZ constant.} The compensated spectra of the three $4096^2$ runs share a nearly straight midrange
(Fig.~\ref{fig:collapse}), and its slope is their clearest common result. For a finite inertial range, the local
diffusion closure
[\onlinecite{ZakharovCascades}, Eq.~(29); \onlinecite{ZakharovPushkarev1999}] gives
\begin{equation}
G(x) = C\,(1 - x/x_d)^{1/3},\quad x_d = (k_d/k_*)^{1/2},
\label{eq:closure}
\end{equation}
where $k_d$ is the dissipation wavenumber; for the ramp, $k_d = (P/Q)^2\simeq0.93k_*$ (End Matter~B). The
leading-order correction to the KZ level is linear in $x$:
\begin{equation}
G(x) \simeq C(1 - bx),\quad b = \frac{1}{3x_d}.
\label{eq:linear}
\end{equation}
Fitted to the three runs together over $0.37\le x\le0.60$, Eq.~\eqref{eq:linear} gives
\begin{equation}
C = 0.198,\quad b = 0.85.
\end{equation}
The slope is the same run by run ($b = 0.84$--$0.86$) and steeper than the closure's: with the damping's $k_d$,
Eq.~\eqref{eq:closure} gives $b = 0.35$, and fitted with a line over the same windows only $0.49$--$0.57$.
The intercept comes close to kinetic theory. The collision integral gives $0.203$~\cite{GZ2017}, other kinetic
estimates $0.219$~\cite{Zakharov2010PS} and $0.21\pm0.01$~\cite{BZ2017}, while the laboratory result
corresponds to $0.143\pm0.016$ in our convention~\cite{Deike2015} (End Matter~B). Other midrange windows give
$C$ between $0.194$ and $0.200$, and the three runs lie within $3.5\%$ of the joint line, the most weakly forced
one highest (End Matter~C).

Besides that spread, the main uncertainty in $C$ is the extrapolation:
fits that include the bend toward the forcing give $C\simeq0.18$ on every run (End Matter~C).

\paragraph{The steepness grows with resolution.} Short waves carry little energy but tilt the
surface sharply. In a $k^{-4}$ spectrum the slope variance in an octave grows as $k^{1/2}$.
Adding octaves therefore steepens the surface even as the spectrum at fixed $k$ settles.
Figure~\ref{fig:summary} shows that the accepted rungs follow the resulting law
$\varepsilon^2\simeq aN^{1/2}-B$ (End Matter~A). The law needs a flux that no longer changes with the grid,
and from $1024^2$ on the energy throughput has leveled off in every ladder (Fig.~\ref{fig:summary}, right). Its leading
term gives $\varepsilon\sim N^{1/4}$ if the scaling persists.

\paragraph{The end of the ladder.} Three of the five $4096^2$ runs settled, and the two most strongly
forced developed a local short-wave instability. In the event we examine, linear propagation from
the padded state reproduces the energy map just before failure (correlation $0.98$) and places its
strongest focus at the failure site (Fig.~\ref{fig:patches}). Short waves then grow rapidly there and
the truncated model fails. Damping the newly opened short-wave band suppressed the instability
over the tested interval (End Matter~D). How this failure relates to physical wave breaking remains
open~\cite{KPZ2019,ABN2014,DucheneMelinand2024}.

\paragraph{Discussion.} Refinement reveals why a gravity-wave spectrum can look steeper than
$k^{-4}$ even while its long waves approach the KZ form. The bend spreads below the onset of
damping, yet it moves to shorter waves with the cutoff. A slope near $-4.2$ appears in these runs
without breaking and without a condensate, which the forcing excludes. It is similar to the slope previously
attributed to whitecapping in a simulation with both direct and inverse cascades~\cite{KorotkevichZakharov2015}. When the damping strength is
varied at fixed resolution, the dissipation scale can move as well~\cite{ZhangPan2026}. Here the
ramp and the numerical cutoff move together.

At the highest resolution the KZ constant extrapolates to $0.198$, close to the collision-integral
value $0.203$. The same spectrum that gives this agreement adds progressively
more slope at shorter wavelengths. The focal event shows where the reduced model gives way. A
sink that acts in those steep patches~\cite{TPC2012,SeiffertDucrozet2018,ZKPR2007,KPZ2019} would let us
measure how much of the cascade flux breaking removes and test whether a Phillips-type spectrum
emerges~\cite{Phillips1958,NewellZakharov2008}.

\begin{acknowledgments}
The runs were made at the Center for Computational Research of the University at Buffalo and on the Empire AI
Alpha and Beta systems. Support provided by the Center for Computational Research at the University at
Buffalo~\cite{CCR}. We gratefully acknowledge use of the research computing resources of the Empire AI
Consortium, Inc, with support from Empire State Development of the State of New York, the Simons Foundation,
and the Secunda Family Foundation~\cite{Bloom2025EmpireAI}. This work used Jetstream2 at Indiana University
through allocation MTH260184 from the Advanced Cyberinfrastructure Coordination
Ecosystem: Services \& Support (ACCESS) program, which is supported by National Science Foundation grants
\#2138259, \#2138286, \#2138307, \#2137603, and \#2138296~\cite{Hancock2021Jetstream2,Boerner2023ACCESS}.
The solver uses FFTW~\cite{FFTW3} on CPUs and NVIDIA's cuFFTMp on GPUs; the analysis used
NumPy~\cite{NumPy2020} and SciPy~\cite{SciPy2020}, and the figures gnuplot.
\end{acknowledgments}

\section*{Data Availability}
The data that support the findings of this article are available from the author upon reasonable request.

\section*{AI Use Disclosure}
The author designed the study, set the simulation parameters, and directed the analysis and
interpretation. Under the author's direction, Claude Code (Anthropic, using Claude Opus 5.5,
Sonnet 4.6, and Sonnet 5) and Codex (OpenAI, using GPT-5.6 Sol and GPT-6.2 Sol) assisted with
developing and checking the simulation and analysis code, carrying out runs, analyzing the
output, preparing figures, and revising the manuscript. The numerical results come from the
phase-resolved simulations described here. The checks include comparisons across grid sizes
and a restart of the run that failed at the focal spot (End Matter~A and D).
The author verified the results and takes responsibility for the manuscript.

\bibliography{sw_turbulence}

\begin{thebibliography}{41}%
\makeatletter
\providecommand \@ifxundefined [1]{%
 \@ifx{#1\undefined}
}%
\providecommand \@ifnum [1]{%
 \ifnum #1\expandafter \@firstoftwo
 \else \expandafter \@secondoftwo
 \fi
}%
\providecommand \@ifx [1]{%
 \ifx #1\expandafter \@firstoftwo
 \else \expandafter \@secondoftwo
 \fi
}%
\providecommand \natexlab [1]{#1}%
\providecommand \enquote  [1]{``#1''}%
\providecommand \bibnamefont  [1]{#1}%
\providecommand \bibfnamefont [1]{#1}%
\providecommand \citenamefont [1]{#1}%
\providecommand \href@noop [0]{\@secondoftwo}%
\providecommand \href [0]{\begingroup \@sanitize@url \@href}%
\providecommand \@href[1]{\@@startlink{#1}\@@href}%
\providecommand \@@href[1]{\endgroup#1\@@endlink}%
\providecommand \@sanitize@url [0]{\catcode `\\12\catcode `\$12\catcode
  `\&12\catcode `\#12\catcode `\^12\catcode `\_12\catcode `\%12\relax}%
\providecommand \@@startlink[1]{}%
\providecommand \@@endlink[0]{}%
\providecommand \url  [0]{\begingroup\@sanitize@url \@url }%
\providecommand \@url [1]{\endgroup\@href {#1}{\urlprefix }}%
\providecommand \urlprefix  [0]{URL }%
\providecommand \Eprint [0]{\href }%
\providecommand \doibase [0]{https://doi.org/}%
\providecommand \selectlanguage [0]{\@gobble}%
\providecommand \bibinfo  [0]{\@secondoftwo}%
\providecommand \bibfield  [0]{\@secondoftwo}%
\providecommand \translation [1]{[#1]}%
\providecommand \BibitemOpen [0]{}%
\providecommand \bibitemStop [0]{}%
\providecommand \bibitemNoStop [0]{.\EOS\space}%
\providecommand \EOS [0]{\spacefactor3000\relax}%
\providecommand \BibitemShut  [1]{\csname bibitem#1\endcsname}%
\let\auto@bib@innerbib\@empty
\bibitem [{\citenamefont {Zakharov}\ and\ \citenamefont
  {Filonenko}(1966)}]{ZF1966}%
  \BibitemOpen
  \bibfield  {author} {\bibinfo {author} {\bibfnamefont {V.~E.}\ \bibnamefont
  {Zakharov}}\ and\ \bibinfo {author} {\bibfnamefont {N.~N.}\ \bibnamefont
  {Filonenko}},\ }\bibfield  {title} {\bibinfo {title} {Energy spectrum for
  stochastic oscillations of the surface of a liquid},\ }\href@noop {}
  {\bibfield  {journal} {\bibinfo  {journal} {Doklady Akademii Nauk SSSR}\
  }\textbf {\bibinfo {volume} {170}},\ \bibinfo {pages} {1292} (\bibinfo {year}
  {1966})},\ \bibinfo {note} {in Russian}\BibitemShut {NoStop}%
\bibitem [{\citenamefont {Zakharov}\ \emph {et~al.}(1992)\citenamefont
  {Zakharov}, \citenamefont {L'vov},\ and\ \citenamefont
  {Falkovich}}]{ZLF1992}%
  \BibitemOpen
  \bibfield  {author} {\bibinfo {author} {\bibfnamefont {V.~E.}\ \bibnamefont
  {Zakharov}}, \bibinfo {author} {\bibfnamefont {V.~S.}\ \bibnamefont
  {L'vov}},\ and\ \bibinfo {author} {\bibfnamefont {G.}~\bibnamefont
  {Falkovich}},\ }\href {https://doi.org/10.1007/978-3-642-50052-7} {\emph
  {\bibinfo {title} {Kolmogorov Spectra of Turbulence {I}: Wave Turbulence}}},\
  Springer Series in Nonlinear Dynamics\ (\bibinfo  {publisher} {Springer},\
  \bibinfo {address} {Berlin, Heidelberg},\ \bibinfo {year} {1992})\BibitemShut
  {NoStop}%
\bibitem [{\citenamefont {Nazarenko}(2011)}]{Nazarenko2011}%
  \BibitemOpen
  \bibfield  {author} {\bibinfo {author} {\bibfnamefont {S.}~\bibnamefont
  {Nazarenko}},\ }\href {https://doi.org/10.1007/978-3-642-15942-8} {\emph
  {\bibinfo {title} {Wave Turbulence}}},\ \bibinfo {series} {Lecture Notes in
  Physics}, Vol.\ \bibinfo {volume} {825}\ (\bibinfo  {publisher} {Springer},\
  \bibinfo {address} {Berlin, Heidelberg},\ \bibinfo {year} {2011})\BibitemShut
  {NoStop}%
\bibitem [{\citenamefont {Newell}\ and\ \citenamefont
  {Rumpf}(2011)}]{NewellRumpf2011}%
  \BibitemOpen
  \bibfield  {author} {\bibinfo {author} {\bibfnamefont {A.~C.}\ \bibnamefont
  {Newell}}\ and\ \bibinfo {author} {\bibfnamefont {B.}~\bibnamefont {Rumpf}},\
  }\bibfield  {title} {\bibinfo {title} {Wave turbulence},\ }\href
  {https://doi.org/10.1146/annurev-fluid-122109-160807} {\bibfield  {journal}
  {\bibinfo  {journal} {Annual Review of Fluid Mechanics}\ }\textbf {\bibinfo
  {volume} {43}},\ \bibinfo {pages} {59} (\bibinfo {year} {2011})}\BibitemShut
  {NoStop}%
\bibitem [{\citenamefont {Tanaka}(2001)}]{Tanaka2001}%
  \BibitemOpen
  \bibfield  {author} {\bibinfo {author} {\bibfnamefont {M.}~\bibnamefont
  {Tanaka}},\ }\bibfield  {title} {\bibinfo {title} {Verification of
  {H}asselmann's energy transfer among surface gravity waves by direct
  numerical simulations of primitive equations},\ }\href
  {https://doi.org/10.1017/S0022112001005389} {\bibfield  {journal} {\bibinfo
  {journal} {Journal of Fluid Mechanics}\ }\textbf {\bibinfo {volume} {444}},\
  \bibinfo {pages} {199} (\bibinfo {year} {2001})}\BibitemShut {NoStop}%
\bibitem [{\citenamefont {Onorato}\ \emph {et~al.}(2002)\citenamefont
  {Onorato}, \citenamefont {Osborne}, \citenamefont {Serio}, \citenamefont
  {Resio}, \citenamefont {Pushkarev}, \citenamefont {Zakharov},\ and\
  \citenamefont {Brandini}}]{Onorato2002}%
  \BibitemOpen
  \bibfield  {author} {\bibinfo {author} {\bibfnamefont {M.}~\bibnamefont
  {Onorato}}, \bibinfo {author} {\bibfnamefont {A.~R.}\ \bibnamefont
  {Osborne}}, \bibinfo {author} {\bibfnamefont {M.}~\bibnamefont {Serio}},
  \bibinfo {author} {\bibfnamefont {D.}~\bibnamefont {Resio}}, \bibinfo
  {author} {\bibfnamefont {A.}~\bibnamefont {Pushkarev}}, \bibinfo {author}
  {\bibfnamefont {V.~E.}\ \bibnamefont {Zakharov}},\ and\ \bibinfo {author}
  {\bibfnamefont {C.}~\bibnamefont {Brandini}},\ }\bibfield  {title} {\bibinfo
  {title} {Freely decaying weak turbulence for sea surface gravity waves},\
  }\href {https://doi.org/10.1103/PhysRevLett.89.144501} {\bibfield  {journal}
  {\bibinfo  {journal} {Physical Review Letters}\ }\textbf {\bibinfo {volume}
  {89}},\ \bibinfo {pages} {144501} (\bibinfo {year} {2002})}\BibitemShut
  {NoStop}%
\bibitem [{\citenamefont {Dyachenko}\ \emph {et~al.}(2003)\citenamefont
  {Dyachenko}, \citenamefont {Korotkevich},\ and\ \citenamefont
  {Zakharov}}]{DKZ2003}%
  \BibitemOpen
  \bibfield  {author} {\bibinfo {author} {\bibfnamefont {A.~I.}\ \bibnamefont
  {Dyachenko}}, \bibinfo {author} {\bibfnamefont {A.~O.}\ \bibnamefont
  {Korotkevich}},\ and\ \bibinfo {author} {\bibfnamefont {V.~E.}\ \bibnamefont
  {Zakharov}},\ }\bibfield  {title} {\bibinfo {title} {Weak turbulence of
  gravity waves},\ }\href {https://doi.org/10.1134/1.1595693} {\bibfield
  {journal} {\bibinfo  {journal} {JETP Letters}\ }\textbf {\bibinfo {volume}
  {77}},\ \bibinfo {pages} {546} (\bibinfo {year} {2003})}\BibitemShut
  {NoStop}%
\bibitem [{\citenamefont {Dyachenko}\ \emph {et~al.}(2004)\citenamefont
  {Dyachenko}, \citenamefont {Korotkevich},\ and\ \citenamefont
  {Zakharov}}]{DKZ2004}%
  \BibitemOpen
  \bibfield  {author} {\bibinfo {author} {\bibfnamefont {A.~I.}\ \bibnamefont
  {Dyachenko}}, \bibinfo {author} {\bibfnamefont {A.~O.}\ \bibnamefont
  {Korotkevich}},\ and\ \bibinfo {author} {\bibfnamefont {V.~E.}\ \bibnamefont
  {Zakharov}},\ }\bibfield  {title} {\bibinfo {title} {Weak turbulent
  {K}olmogorov spectrum for surface gravity waves},\ }\href
  {https://doi.org/10.1103/PhysRevLett.92.134501} {\bibfield  {journal}
  {\bibinfo  {journal} {Physical Review Letters}\ }\textbf {\bibinfo {volume}
  {92}},\ \bibinfo {pages} {134501} (\bibinfo {year} {2004})}\BibitemShut
  {NoStop}%
\bibitem [{\citenamefont {Yokoyama}(2004)}]{Yokoyama2004}%
  \BibitemOpen
  \bibfield  {author} {\bibinfo {author} {\bibfnamefont {N.}~\bibnamefont
  {Yokoyama}},\ }\bibfield  {title} {\bibinfo {title} {Statistics of gravity
  waves obtained by direct numerical simulation},\ }\href
  {https://doi.org/10.1017/S0022112003007444} {\bibfield  {journal} {\bibinfo
  {journal} {Journal of Fluid Mechanics}\ }\textbf {\bibinfo {volume} {501}},\
  \bibinfo {pages} {169} (\bibinfo {year} {2004})}\BibitemShut {NoStop}%
\bibitem [{\citenamefont {Korotkevich}\ and\ \citenamefont
  {Zakharov}(2015)}]{KorotkevichZakharov2015}%
  \BibitemOpen
  \bibfield  {author} {\bibinfo {author} {\bibfnamefont {A.~O.}\ \bibnamefont
  {Korotkevich}}\ and\ \bibinfo {author} {\bibfnamefont {V.~E.}\ \bibnamefont
  {Zakharov}},\ }\bibfield  {title} {\bibinfo {title} {Evaluation of a spectral
  line width for the {P}hillips spectrum by means of numerical simulation},\
  }\href {https://doi.org/10.5194/npg-22-325-2015} {\bibfield  {journal}
  {\bibinfo  {journal} {Nonlinear Processes in Geophysics}\ }\textbf {\bibinfo
  {volume} {22}},\ \bibinfo {pages} {325} (\bibinfo {year} {2015})}\BibitemShut
  {NoStop}%
\bibitem [{\citenamefont {Korotkevich}(2008)}]{Korotkevich2008}%
  \BibitemOpen
  \bibfield  {author} {\bibinfo {author} {\bibfnamefont {A.~O.}\ \bibnamefont
  {Korotkevich}},\ }\bibfield  {title} {\bibinfo {title} {Simultaneous
  numerical simulation of direct and inverse cascades in wave turbulence},\
  }\href {https://doi.org/10.1103/PhysRevLett.101.074504} {\bibfield  {journal}
  {\bibinfo  {journal} {Physical Review Letters}\ }\textbf {\bibinfo {volume}
  {101}},\ \bibinfo {pages} {074504} (\bibinfo {year} {2008})}\BibitemShut
  {NoStop}%
\bibitem [{\citenamefont {Korotkevich}(2012)}]{Korotkevich2012}%
  \BibitemOpen
  \bibfield  {author} {\bibinfo {author} {\bibfnamefont {A.~O.}\ \bibnamefont
  {Korotkevich}},\ }\bibfield  {title} {\bibinfo {title} {Influence of the
  condensate and inverse cascade on the direct cascade in wave turbulence},\
  }\href {https://doi.org/10.1016/j.matcom.2010.07.009} {\bibfield  {journal}
  {\bibinfo  {journal} {Mathematics and Computers in Simulation}\ }\textbf
  {\bibinfo {volume} {82}},\ \bibinfo {pages} {1228} (\bibinfo {year}
  {2012})}\BibitemShut {NoStop}%
\bibitem [{\citenamefont {Zhang}\ and\ \citenamefont
  {Pan}(2022)}]{ZhangPan2022}%
  \BibitemOpen
  \bibfield  {author} {\bibinfo {author} {\bibfnamefont {Z.}~\bibnamefont
  {Zhang}}\ and\ \bibinfo {author} {\bibfnamefont {Y.}~\bibnamefont {Pan}},\
  }\bibfield  {title} {\bibinfo {title} {Numerical investigation of turbulence
  of surface gravity waves},\ }\href {https://doi.org/10.1017/jfm.2021.1114}
  {\bibfield  {journal} {\bibinfo  {journal} {Journal of Fluid Mechanics}\
  }\textbf {\bibinfo {volume} {933}},\ \bibinfo {pages} {A58} (\bibinfo {year}
  {2022})}\BibitemShut {NoStop}%
\bibitem [{\citenamefont {Geogjaev}\ and\ \citenamefont
  {Zakharov}(2017)}]{GZ2017}%
  \BibitemOpen
  \bibfield  {author} {\bibinfo {author} {\bibfnamefont {V.~V.}\ \bibnamefont
  {Geogjaev}}\ and\ \bibinfo {author} {\bibfnamefont {V.~E.}\ \bibnamefont
  {Zakharov}},\ }\bibfield  {title} {\bibinfo {title} {Numerical and analytical
  calculations of the parameters of power-law spectra for deep water gravity
  waves},\ }\href {https://doi.org/10.1134/S0021364017150012} {\bibfield
  {journal} {\bibinfo  {journal} {JETP Letters}\ }\textbf {\bibinfo {volume}
  {106}},\ \bibinfo {pages} {184} (\bibinfo {year} {2017})}\BibitemShut
  {NoStop}%
\bibitem [{\citenamefont {Zakharov}(2010)}]{Zakharov2010PS}%
  \BibitemOpen
  \bibfield  {author} {\bibinfo {author} {\bibfnamefont {V.~E.}\ \bibnamefont
  {Zakharov}},\ }\bibfield  {title} {\bibinfo {title} {Energy balance in a
  wind-driven sea},\ }\href
  {https://doi.org/10.1088/0031-8949/2010/T142/014052} {\bibfield  {journal}
  {\bibinfo  {journal} {Physica Scripta}\ }\textbf {\bibinfo {volume} {T142}},\
  \bibinfo {pages} {014052} (\bibinfo {year} {2010})}\BibitemShut {NoStop}%
\bibitem [{\citenamefont {Badulin}\ and\ \citenamefont
  {Zakharov}(2017)}]{BZ2017}%
  \BibitemOpen
  \bibfield  {author} {\bibinfo {author} {\bibfnamefont {S.~I.}\ \bibnamefont
  {Badulin}}\ and\ \bibinfo {author} {\bibfnamefont {V.~E.}\ \bibnamefont
  {Zakharov}},\ }\bibfield  {title} {\bibinfo {title} {Ocean swell within the
  kinetic equation for water waves},\ }\href
  {https://doi.org/10.5194/npg-24-237-2017} {\bibfield  {journal} {\bibinfo
  {journal} {Nonlinear Processes in Geophysics}\ }\textbf {\bibinfo {volume}
  {24}},\ \bibinfo {pages} {237} (\bibinfo {year} {2017})}\BibitemShut
  {NoStop}%
\bibitem [{\citenamefont {Deike}\ \emph {et~al.}(2015)\citenamefont {Deike},
  \citenamefont {Miquel}, \citenamefont {Guti{\'e}rrez}, \citenamefont {Jamin},
  \citenamefont {Semin}, \citenamefont {Berhanu}, \citenamefont {Falcon},\ and\
  \citenamefont {Bonnefoy}}]{Deike2015}%
  \BibitemOpen
  \bibfield  {author} {\bibinfo {author} {\bibfnamefont {L.}~\bibnamefont
  {Deike}}, \bibinfo {author} {\bibfnamefont {B.}~\bibnamefont {Miquel}},
  \bibinfo {author} {\bibfnamefont {P.}~\bibnamefont {Guti{\'e}rrez}}, \bibinfo
  {author} {\bibfnamefont {T.}~\bibnamefont {Jamin}}, \bibinfo {author}
  {\bibfnamefont {B.}~\bibnamefont {Semin}}, \bibinfo {author} {\bibfnamefont
  {M.}~\bibnamefont {Berhanu}}, \bibinfo {author} {\bibfnamefont
  {E.}~\bibnamefont {Falcon}},\ and\ \bibinfo {author} {\bibfnamefont
  {F.}~\bibnamefont {Bonnefoy}},\ }\bibfield  {title} {\bibinfo {title} {Role
  of the basin boundary conditions in gravity wave turbulence},\ }\href
  {https://doi.org/10.1017/jfm.2015.494} {\bibfield  {journal} {\bibinfo
  {journal} {Journal of Fluid Mechanics}\ }\textbf {\bibinfo {volume} {781}},\
  \bibinfo {pages} {196} (\bibinfo {year} {2015})}\BibitemShut {NoStop}%
\bibitem [{\citenamefont {Biven}\ \emph {et~al.}(2001)\citenamefont {Biven},
  \citenamefont {Nazarenko},\ and\ \citenamefont {Newell}}]{BNN2001}%
  \BibitemOpen
  \bibfield  {author} {\bibinfo {author} {\bibfnamefont {L.}~\bibnamefont
  {Biven}}, \bibinfo {author} {\bibfnamefont {S.~V.}\ \bibnamefont
  {Nazarenko}},\ and\ \bibinfo {author} {\bibfnamefont {A.~C.}\ \bibnamefont
  {Newell}},\ }\bibfield  {title} {\bibinfo {title} {Breakdown of wave
  turbulence and the onset of intermittency},\ }\href
  {https://doi.org/10.1016/S0375-9601(01)00016-0} {\bibfield  {journal}
  {\bibinfo  {journal} {Physics Letters A}\ }\textbf {\bibinfo {volume}
  {280}},\ \bibinfo {pages} {28} (\bibinfo {year} {2001})}\BibitemShut
  {NoStop}%
\bibitem [{\citenamefont {Newell}\ and\ \citenamefont
  {Zakharov}(2008)}]{NewellZakharov2008}%
  \BibitemOpen
  \bibfield  {author} {\bibinfo {author} {\bibfnamefont {A.~C.}\ \bibnamefont
  {Newell}}\ and\ \bibinfo {author} {\bibfnamefont {V.~E.}\ \bibnamefont
  {Zakharov}},\ }\bibfield  {title} {\bibinfo {title} {The role of the
  generalized {P}hillips' spectrum in wave turbulence},\ }\href
  {https://doi.org/10.1016/j.physleta.2008.03.043} {\bibfield  {journal}
  {\bibinfo  {journal} {Physics Letters A}\ }\textbf {\bibinfo {volume}
  {372}},\ \bibinfo {pages} {4230} (\bibinfo {year} {2008})}\BibitemShut
  {NoStop}%
\bibitem [{\citenamefont {Zakharov}(1968)}]{Zakharov1968}%
  \BibitemOpen
  \bibfield  {author} {\bibinfo {author} {\bibfnamefont {V.~E.}\ \bibnamefont
  {Zakharov}},\ }\bibfield  {title} {\bibinfo {title} {Stability of periodic
  waves of finite amplitude on the surface of a deep fluid},\ }\href
  {https://doi.org/10.1007/BF00913182} {\bibfield  {journal} {\bibinfo
  {journal} {Journal of Applied Mechanics and Technical Physics}\ }\textbf
  {\bibinfo {volume} {9}},\ \bibinfo {pages} {190} (\bibinfo {year}
  {1968})}\BibitemShut {NoStop}%
\bibitem [{\citenamefont {Cox}\ and\ \citenamefont
  {Matthews}(2002)}]{CoxMatthews2002}%
  \BibitemOpen
  \bibfield  {author} {\bibinfo {author} {\bibfnamefont {S.~M.}\ \bibnamefont
  {Cox}}\ and\ \bibinfo {author} {\bibfnamefont {P.~C.}\ \bibnamefont
  {Matthews}},\ }\bibfield  {title} {\bibinfo {title} {Exponential time
  differencing for stiff systems},\ }\href
  {https://doi.org/10.1006/jcph.2002.6995} {\bibfield  {journal} {\bibinfo
  {journal} {Journal of Computational Physics}\ }\textbf {\bibinfo {volume}
  {176}},\ \bibinfo {pages} {430} (\bibinfo {year} {2002})}\BibitemShut
  {NoStop}%
\bibitem [{\citenamefont {Kassam}\ and\ \citenamefont
  {Trefethen}(2005)}]{KassamTrefethen2005}%
  \BibitemOpen
  \bibfield  {author} {\bibinfo {author} {\bibfnamefont {A.-K.}\ \bibnamefont
  {Kassam}}\ and\ \bibinfo {author} {\bibfnamefont {L.~N.}\ \bibnamefont
  {Trefethen}},\ }\bibfield  {title} {\bibinfo {title} {Fourth-order
  time-stepping for stiff {PDE}s},\ }\href
  {https://doi.org/10.1137/S1064827502410633} {\bibfield  {journal} {\bibinfo
  {journal} {SIAM Journal on Scientific Computing}\ }\textbf {\bibinfo {volume}
  {26}},\ \bibinfo {pages} {1214} (\bibinfo {year} {2005})}\BibitemShut
  {NoStop}%
\bibitem [{\citenamefont {Zakharov}(2015)}]{ZakharovCascades}%
  \BibitemOpen
  \bibfield  {author} {\bibinfo {author} {\bibfnamefont {V.~E.}\ \bibnamefont
  {Zakharov}},\ }\href@noop {} {\bibinfo {title} {Direct and inverse cascades
  in the wind-driven sea}} (\bibinfo {year} {2015}),\ \Eprint
  {https://arxiv.org/abs/1502.02628} {arXiv:1502.02628} \BibitemShut {NoStop}%
\bibitem [{\citenamefont {Zakharov}\ and\ \citenamefont
  {Pushkarev}(1999)}]{ZakharovPushkarev1999}%
  \BibitemOpen
  \bibfield  {author} {\bibinfo {author} {\bibfnamefont {V.~E.}\ \bibnamefont
  {Zakharov}}\ and\ \bibinfo {author} {\bibfnamefont {A.~N.}\ \bibnamefont
  {Pushkarev}},\ }\bibfield  {title} {\bibinfo {title} {Diffusion model of
  interacting gravity waves on the surface of deep fluid},\ }\href
  {https://doi.org/10.5194/npg-6-1-1999} {\bibfield  {journal} {\bibinfo
  {journal} {Nonlinear Processes in Geophysics}\ }\textbf {\bibinfo {volume}
  {6}},\ \bibinfo {pages} {1} (\bibinfo {year} {1999})}\BibitemShut {NoStop}%
\bibitem [{\citenamefont {Korotkevich}\ \emph {et~al.}(2019)\citenamefont
  {Korotkevich}, \citenamefont {Prokofiev},\ and\ \citenamefont
  {Zakharov}}]{KPZ2019}%
  \BibitemOpen
  \bibfield  {author} {\bibinfo {author} {\bibfnamefont {A.~O.}\ \bibnamefont
  {Korotkevich}}, \bibinfo {author} {\bibfnamefont {A.~O.}\ \bibnamefont
  {Prokofiev}},\ and\ \bibinfo {author} {\bibfnamefont {V.~E.}\ \bibnamefont
  {Zakharov}},\ }\bibfield  {title} {\bibinfo {title} {On the dissipation rate
  of ocean waves due to white capping},\ }\href
  {https://doi.org/10.1134/S0021364019050035} {\bibfield  {journal} {\bibinfo
  {journal} {JETP Letters}\ }\textbf {\bibinfo {volume} {109}},\ \bibinfo
  {pages} {309} (\bibinfo {year} {2019})}\BibitemShut {NoStop}%
\bibitem [{\citenamefont {Ambrose}\ \emph {et~al.}(2014)\citenamefont
  {Ambrose}, \citenamefont {Bona},\ and\ \citenamefont {Nicholls}}]{ABN2014}%
  \BibitemOpen
  \bibfield  {author} {\bibinfo {author} {\bibfnamefont {D.~M.}\ \bibnamefont
  {Ambrose}}, \bibinfo {author} {\bibfnamefont {J.~L.}\ \bibnamefont {Bona}},\
  and\ \bibinfo {author} {\bibfnamefont {D.~P.}\ \bibnamefont {Nicholls}},\
  }\bibfield  {title} {\bibinfo {title} {On ill-posedness of truncated series
  models for water waves},\ }\href {https://doi.org/10.1098/rspa.2013.0849}
  {\bibfield  {journal} {\bibinfo  {journal} {Proceedings of the Royal Society
  A}\ }\textbf {\bibinfo {volume} {470}},\ \bibinfo {pages} {20130849}
  (\bibinfo {year} {2014})}\BibitemShut {NoStop}%
\bibitem [{\citenamefont {Duch{\^e}ne}\ and\ \citenamefont
  {Melinand}(2024)}]{DucheneMelinand2024}%
  \BibitemOpen
  \bibfield  {author} {\bibinfo {author} {\bibfnamefont {V.}~\bibnamefont
  {Duch{\^e}ne}}\ and\ \bibinfo {author} {\bibfnamefont {B.}~\bibnamefont
  {Melinand}},\ }\bibfield  {title} {\bibinfo {title} {Rectification of a deep
  water model for surface gravity waves},\ }\href
  {https://doi.org/10.2140/paa.2024.6.73} {\bibfield  {journal} {\bibinfo
  {journal} {Pure and Applied Analysis}\ }\textbf {\bibinfo {volume} {6}},\
  \bibinfo {pages} {73} (\bibinfo {year} {2024})}\BibitemShut {NoStop}%
\bibitem [{\citenamefont {Zhang}\ and\ \citenamefont
  {Pan}(2026)}]{ZhangPan2026}%
  \BibitemOpen
  \bibfield  {author} {\bibinfo {author} {\bibfnamefont {Z.}~\bibnamefont
  {Zhang}}\ and\ \bibinfo {author} {\bibfnamefont {Y.}~\bibnamefont {Pan}},\
  }\href@noop {} {\bibinfo {title} {Kolmogorov scale in turbulence of surface
  gravity waves}} (\bibinfo {year} {2026}),\ \bibinfo {note} {preprint,
  submitted 22 Sep 2026},\ \Eprint {https://arxiv.org/abs/2609.25600}
  {arXiv:2609.25600 [physics.flu-dyn]} \BibitemShut {NoStop}%
\bibitem [{\citenamefont {Tian}\ \emph {et~al.}(2012)\citenamefont {Tian},
  \citenamefont {Perlin},\ and\ \citenamefont {Choi}}]{TPC2012}%
  \BibitemOpen
  \bibfield  {author} {\bibinfo {author} {\bibfnamefont {Z.}~\bibnamefont
  {Tian}}, \bibinfo {author} {\bibfnamefont {M.}~\bibnamefont {Perlin}},\ and\
  \bibinfo {author} {\bibfnamefont {W.}~\bibnamefont {Choi}},\ }\bibfield
  {title} {\bibinfo {title} {An eddy viscosity model for two-dimensional
  breaking waves and its validation with laboratory experiments},\ }\href
  {https://doi.org/10.1063/1.3687508} {\bibfield  {journal} {\bibinfo
  {journal} {Physics of Fluids}\ }\textbf {\bibinfo {volume} {24}},\ \bibinfo
  {pages} {036601} (\bibinfo {year} {2012})}\BibitemShut {NoStop}%
\bibitem [{\citenamefont {Seiffert}\ and\ \citenamefont
  {Ducrozet}(2018)}]{SeiffertDucrozet2018}%
  \BibitemOpen
  \bibfield  {author} {\bibinfo {author} {\bibfnamefont {B.~R.}\ \bibnamefont
  {Seiffert}}\ and\ \bibinfo {author} {\bibfnamefont {G.}~\bibnamefont
  {Ducrozet}},\ }\bibfield  {title} {\bibinfo {title} {Simulation of breaking
  waves using the high-order spectral method with laboratory experiments:
  wave-breaking energy dissipation},\ }\href
  {https://doi.org/10.1007/s10236-017-1119-3} {\bibfield  {journal} {\bibinfo
  {journal} {Ocean Dynamics}\ }\textbf {\bibinfo {volume} {68}},\ \bibinfo
  {pages} {65} (\bibinfo {year} {2018})}\BibitemShut {NoStop}%
\bibitem [{\citenamefont {Zakharov}\ \emph {et~al.}(2007)\citenamefont
  {Zakharov}, \citenamefont {Korotkevich}, \citenamefont {Pushkarev},\ and\
  \citenamefont {Resio}}]{ZKPR2007}%
  \BibitemOpen
  \bibfield  {author} {\bibinfo {author} {\bibfnamefont {V.~E.}\ \bibnamefont
  {Zakharov}}, \bibinfo {author} {\bibfnamefont {A.~O.}\ \bibnamefont
  {Korotkevich}}, \bibinfo {author} {\bibfnamefont {A.}~\bibnamefont
  {Pushkarev}},\ and\ \bibinfo {author} {\bibfnamefont {D.}~\bibnamefont
  {Resio}},\ }\bibfield  {title} {\bibinfo {title} {Coexistence of weak and
  strong wave turbulence in a swell propagation},\ }\href
  {https://doi.org/10.1103/PhysRevLett.99.164501} {\bibfield  {journal}
  {\bibinfo  {journal} {Physical Review Letters}\ }\textbf {\bibinfo {volume}
  {99}},\ \bibinfo {pages} {164501} (\bibinfo {year} {2007})}\BibitemShut
  {NoStop}%
\bibitem [{\citenamefont {Phillips}(1958)}]{Phillips1958}%
  \BibitemOpen
  \bibfield  {author} {\bibinfo {author} {\bibfnamefont {O.~M.}\ \bibnamefont
  {Phillips}},\ }\bibfield  {title} {\bibinfo {title} {The equilibrium range in
  the spectrum of wind-generated waves},\ }\href
  {https://doi.org/10.1017/S0022112058000550} {\bibfield  {journal} {\bibinfo
  {journal} {Journal of Fluid Mechanics}\ }\textbf {\bibinfo {volume} {4}},\
  \bibinfo {pages} {426} (\bibinfo {year} {1958})}\BibitemShut {NoStop}%
\bibitem [{CCR(2026)}]{CCR}%
  \BibitemOpen
  \href@noop {} {\bibinfo {title} {{Center for Computational Research,
  University at Buffalo}}},\ \bibinfo {howpublished}
  {\url{https://ubir.buffalo.edu/xmlui/handle/10477/79221}} (\bibinfo {year}
  {2026}),\ \bibinfo {note} {accessed November 2026}\BibitemShut {NoStop}%
\bibitem [{\citenamefont {Bloom}\ \emph {et~al.}(2025)\citenamefont {Bloom},
  \citenamefont {Brumberg}, \citenamefont {Fisk}, \citenamefont {Harrison},
  \citenamefont {Hull}, \citenamefont {Ramasubramanian}, \citenamefont
  {Van~Vliet},\ and\ \citenamefont {Wing}}]{Bloom2025EmpireAI}%
  \BibitemOpen
  \bibfield  {author} {\bibinfo {author} {\bibfnamefont {S.}~\bibnamefont
  {Bloom}}, \bibinfo {author} {\bibfnamefont {J.~C.}\ \bibnamefont {Brumberg}},
  \bibinfo {author} {\bibfnamefont {I.}~\bibnamefont {Fisk}}, \bibinfo {author}
  {\bibfnamefont {R.~J.}\ \bibnamefont {Harrison}}, \bibinfo {author}
  {\bibfnamefont {R.}~\bibnamefont {Hull}}, \bibinfo {author} {\bibfnamefont
  {M.}~\bibnamefont {Ramasubramanian}}, \bibinfo {author} {\bibfnamefont
  {K.}~\bibnamefont {Van~Vliet}},\ and\ \bibinfo {author} {\bibfnamefont
  {J.}~\bibnamefont {Wing}},\ }\bibfield  {title} {\bibinfo {title} {Empire
  {AI}: A new model for provisioning {AI} and {HPC} for academic research in
  the public good},\ }in\ \href {https://doi.org/10.1145/3708035.3736070}
  {\emph {\bibinfo {booktitle} {Practice and Experience in Advanced Research
  Computing ({PEARC} '25)}}}\ (\bibinfo  {publisher} {ACM},\ \bibinfo {address}
  {New York},\ \bibinfo {year} {2025})\BibitemShut {NoStop}%
\bibitem [{\citenamefont {Hancock}\ \emph {et~al.}(2021)\citenamefont
  {Hancock}, \citenamefont {Fischer}, \citenamefont {Lowe}, \citenamefont
  {Snapp-Childs}, \citenamefont {Pierce}, \citenamefont {Marru}, \citenamefont
  {Coulter}, \citenamefont {Vaughn}, \citenamefont {Beck}, \citenamefont
  {Merchant}, \citenamefont {Skidmore},\ and\ \citenamefont
  {Jacobs}}]{Hancock2021Jetstream2}%
  \BibitemOpen
  \bibfield  {author} {\bibinfo {author} {\bibfnamefont {D.~Y.}\ \bibnamefont
  {Hancock}}, \bibinfo {author} {\bibfnamefont {J.}~\bibnamefont {Fischer}},
  \bibinfo {author} {\bibfnamefont {J.~M.}\ \bibnamefont {Lowe}}, \bibinfo
  {author} {\bibfnamefont {W.}~\bibnamefont {Snapp-Childs}}, \bibinfo {author}
  {\bibfnamefont {M.}~\bibnamefont {Pierce}}, \bibinfo {author} {\bibfnamefont
  {S.}~\bibnamefont {Marru}}, \bibinfo {author} {\bibfnamefont {J.~E.}\
  \bibnamefont {Coulter}}, \bibinfo {author} {\bibfnamefont {M.}~\bibnamefont
  {Vaughn}}, \bibinfo {author} {\bibfnamefont {B.}~\bibnamefont {Beck}},
  \bibinfo {author} {\bibfnamefont {N.}~\bibnamefont {Merchant}}, \bibinfo
  {author} {\bibfnamefont {E.}~\bibnamefont {Skidmore}},\ and\ \bibinfo
  {author} {\bibfnamefont {G.}~\bibnamefont {Jacobs}},\ }\bibfield  {title}
  {\bibinfo {title} {Jetstream2: Accelerating cloud computing via
  {J}etstream},\ }in\ \href {https://doi.org/10.1145/3437359.3465565} {\emph
  {\bibinfo {booktitle} {Practice and Experience in Advanced Research Computing
  ({PEARC} '21)}}}\ (\bibinfo  {publisher} {ACM},\ \bibinfo {address} {New
  York},\ \bibinfo {year} {2021})\BibitemShut {NoStop}%
\bibitem [{\citenamefont {Boerner}\ \emph {et~al.}(2023)\citenamefont
  {Boerner}, \citenamefont {Deems}, \citenamefont {Furlani}, \citenamefont
  {Knuth},\ and\ \citenamefont {Towns}}]{Boerner2023ACCESS}%
  \BibitemOpen
  \bibfield  {author} {\bibinfo {author} {\bibfnamefont {T.~J.}\ \bibnamefont
  {Boerner}}, \bibinfo {author} {\bibfnamefont {S.}~\bibnamefont {Deems}},
  \bibinfo {author} {\bibfnamefont {T.~R.}\ \bibnamefont {Furlani}}, \bibinfo
  {author} {\bibfnamefont {S.~L.}\ \bibnamefont {Knuth}},\ and\ \bibinfo
  {author} {\bibfnamefont {J.}~\bibnamefont {Towns}},\ }\bibfield  {title}
  {\bibinfo {title} {{ACCESS}: Advancing innovation: {NSF}'s {A}dvanced
  {C}yberinfrastructure {C}oordination {E}cosystem: {S}ervices \& {S}upport},\
  }in\ \href {https://doi.org/10.1145/3569951.3597559} {\emph {\bibinfo
  {booktitle} {Practice and Experience in Advanced Research Computing ({PEARC}
  '23)}}}\ (\bibinfo  {publisher} {ACM},\ \bibinfo {address} {New York},\
  \bibinfo {year} {2023})\ pp.\ \bibinfo {pages} {173--176}\BibitemShut
  {NoStop}%
\bibitem [{\citenamefont {Frigo}\ and\ \citenamefont {Johnson}(2005)}]{FFTW3}%
  \BibitemOpen
  \bibfield  {author} {\bibinfo {author} {\bibfnamefont {M.}~\bibnamefont
  {Frigo}}\ and\ \bibinfo {author} {\bibfnamefont {S.~G.}\ \bibnamefont
  {Johnson}},\ }\bibfield  {title} {\bibinfo {title} {The design and
  implementation of {FFTW3}},\ }\href
  {https://doi.org/10.1109/JPROC.2004.840301} {\bibfield  {journal} {\bibinfo
  {journal} {Proceedings of the IEEE}\ }\textbf {\bibinfo {volume} {93}},\
  \bibinfo {pages} {216} (\bibinfo {year} {2005})}\BibitemShut {NoStop}%
\bibitem [{\citenamefont {Harris}\ \emph {et~al.}(2020)\citenamefont {Harris}
  \emph {et~al.}}]{NumPy2020}%
  \BibitemOpen
  \bibfield  {author} {\bibinfo {author} {\bibfnamefont {C.~R.}\ \bibnamefont
  {Harris}} \emph {et~al.},\ }\bibfield  {title} {\bibinfo {title} {Array
  programming with {NumPy}},\ }\href
  {https://doi.org/10.1038/s41586-020-2649-2} {\bibfield  {journal} {\bibinfo
  {journal} {Nature}\ }\textbf {\bibinfo {volume} {585}},\ \bibinfo {pages}
  {357} (\bibinfo {year} {2020})}\BibitemShut {NoStop}%
\bibitem [{\citenamefont {Virtanen}\ \emph {et~al.}(2020)\citenamefont
  {Virtanen} \emph {et~al.}}]{SciPy2020}%
  \BibitemOpen
  \bibfield  {author} {\bibinfo {author} {\bibfnamefont {P.}~\bibnamefont
  {Virtanen}} \emph {et~al.},\ }\bibfield  {title} {\bibinfo {title} {{SciPy}
  1.0: fundamental algorithms for scientific computing in {Python}},\ }\href
  {https://doi.org/10.1038/s41592-019-0686-2} {\bibfield  {journal} {\bibinfo
  {journal} {Nature Methods}\ }\textbf {\bibinfo {volume} {17}},\ \bibinfo
  {pages} {261} (\bibinfo {year} {2020})}\BibitemShut {NoStop}%
\bibitem [{\citenamefont {Zhang}\ and\ \citenamefont
  {Pan}(2025)}]{ZhangPan2025}%
  \BibitemOpen
  \bibfield  {author} {\bibinfo {author} {\bibfnamefont {Z.}~\bibnamefont
  {Zhang}}\ and\ \bibinfo {author} {\bibfnamefont {Y.}~\bibnamefont {Pan}},\
  }\bibfield  {title} {\bibinfo {title} {Role of triad interactions in spectral
  evolution of surface gravity waves in deep water},\ }\href
  {https://doi.org/10.1017/jfm.2025.234} {\bibfield  {journal} {\bibinfo
  {journal} {Journal of Fluid Mechanics}\ }\textbf {\bibinfo {volume} {1008}},\
  \bibinfo {pages} {A41} (\bibinfo {year} {2025})}\BibitemShut {NoStop}%
\bibitem [{\citenamefont {Craig}\ and\ \citenamefont
  {Sulem}(1993)}]{CraigSulem1993}%
  \BibitemOpen
  \bibfield  {author} {\bibinfo {author} {\bibfnamefont {W.}~\bibnamefont
  {Craig}}\ and\ \bibinfo {author} {\bibfnamefont {C.}~\bibnamefont {Sulem}},\
  }\bibfield  {title} {\bibinfo {title} {Numerical simulation of gravity
  waves},\ }\href {https://doi.org/10.1006/jcph.1993.1164} {\bibfield
  {journal} {\bibinfo  {journal} {Journal of Computational Physics}\ }\textbf
  {\bibinfo {volume} {108}},\ \bibinfo {pages} {73} (\bibinfo {year}
  {1993})}\BibitemShut {NoStop}%
\end{thebibliography}%

\section*{End Matter}

\paragraph{A. Rungs and convergence.} Group $g_n$ spans the wavenumbers from the damping onset
of the grid below to that of its own grid, with $g_1$ starting at $k_2$. Its steepness $\varepsilon_g$ is
Eq.~\eqref{eq:epsdef}; averaged over time, $\varepsilon_g^2$ is the integral~\eqref{eq:eps} over the group. A rung is accepted when every group's
$\varepsilon_g$ changes by less
than $2$--$3\%$ over a window of about the slowest group's relaxation time $\tau$ (from a fit
$\varepsilon_g^2 = S - De^{-(t - t_p)/\tau}$ after the padding at $t_p$), and again over a verification window, over which its averages (spectra, $P$, $Q$, $\varepsilon$) are taken.
The free modes turn over in $0.5$--$3\times10^6$ time units, $10^5$--$10^6$ periods of the forced waves.
Local exponents are least-squares slopes of $\ln n_k$ against $\ln k$ over $k/1.15$ to $1.15k$.
A group gains $40$--$75\%$ in slope at the first doubling after it opens, $7$--$12\%$ at the second and
about $2\%$ at the third ($\hb = 10^{-3}$). In Fig.~\ref{fig:groups}, from $2048^2$ to $4096^2$, $g_5$ fills
from $0.003$ to $0.035$, $g_4$ rises from $0.028$ to $0.040$, $g_3$ from $0.035$ to $0.037$, and $g_1$ and
$g_2$ change by less than $0.001$. At $k = 80$ the exponent is $-4.61$, $-4.22$ and $-4.16$ at $1024^2$,
$2048^2$ and $4096^2$ for $\hb = 3.2\times10^{-4}$; near the forcing, $14\le k\le26$, the level rises by
$6$--$8\%$ and then by $1\%$. In the ladder of Fig.~\ref{fig:nk} the damping removes $P = 1.31$, $5.55$,
$8.05$, $8.21$ and $8.05\times10^{-12}$ per unit area from $256^2$ to $4096^2$. At fixed $k$,
Eq.~\eqref{eq:G} predicts an inherited group's gain as the flux increase, $(P_{2N}/P_N)^{1/3}$, times the
change along the curve, $G(x/\sqrt2)/G(x)$. With the line of Fig.~\ref{fig:collapse}, the predicted gains in
mean-square slope over $25\le|\bk|\le51$ from $512^2$ to $1024^2$ agree with the measured ones within $4\%$ in
all seven ladders; the flux factors are $1.08$--$1.28$.

At $2048^2$--$4096^2$ the local exponent along the collapsed curve is $-4.07$, $-4.16$,
$-4.25$ and $-4.42$ at $k/k_* = 0.055$, $0.11$, $0.18$ and $0.28$. At $1024^2$ and
$k=0.15k_*$ the compensated level varies from $0.140$ to $0.145$ across seven bands while $P$ varies
by a factor of $84$.

\emph{Slope scaling.} Equation~\eqref{eq:G} in Eq.~\eqref{eq:eps} gives
\begin{equation}
\varepsilon^2 = 4\pi P^{1/3}k_*^{1/2}\int\limits_{x_2}^{1}G(x)\,dx,
\label{eq:slope}
\end{equation}
with $x_2 = (k_2/k_*)^{1/2}$. Three properties of the ladders turn this into a law in $N$:
$P$ is independent of $N$ from $1024^2$ on (to $7\%$), $G$ is one function for every grid (up to the
drift), and $G\simeq C$ near the forcing, where $x\ll1$. Then $\varepsilon^2 \simeq aN^{1/2} - B$, with
$a = 2\pi P^{1/3}\int_0^1G\,dx$ and $B = 4\pi CP^{1/3}k_2^{1/2}$. Each doubling adds an octave whose
contribution to $\varepsilon^2$ grows as $k^{1/2}$, even as the spectrum at fixed $k$ approaches $k^{-4}$.
The ladders follow this law over the tested range (Fig.~\ref{fig:summary}). If the scaling persists,
it implies unbounded growth as $\varepsilon\sim N^{1/4}$. As a check, a $k^{-4}$ spectrum at the
level measured at $4096^2$, from $k_2$ to the effective cutoff $0.4k_*$ inferred from the $2048^2$ and $4096^2$
spectra, gives the steepness of the $1024^2$ to
$4096^2$ rungs within $3.3\%$. Fitted to the top three rungs of each ladder, the law holds within $0.6\%$
($4$, $3.2$ and $2\times10^{-4}$, $1024^2$--$4096^2$) and $1.5\%$ ($10^{-3}$ and $5\times10^{-4}$,
$512^2$--$2048^2$). The gain per doubling is $1.23$ from $2048^2$ to $4096^2$, falling toward
$2^{1/4} = 1.19$.

\paragraph{B. Conventions, flux and normalization.} The spectra are per unit area: with Fourier coefficients
normalized by the number of modes, $n_\bk$ is the time average of $|a_\bk|^2$, and $\hb$ is $4\pi^2$ times the
band's $\sum\omega_k|a_\bk|^2$. The kinetic-theory form
$E(\omega,\theta) = 2C_pg^{4/3}P^{1/3}\omega^{-4}$~\cite{BZ2017}, with $d^2k = 2k\omega\,d\omega\,d\theta$,
with the elevation variance $\omega n\,d^2k/g$, is $n = C_pP^{1/3}k^{-4}$: $C_p$ and our $C$ are the same constant. The angle-integrated frequency spectrum
of the elevation is $S(\omega) = 4\pi CP^{1/3}g\omega^{-4}$, the factor the laboratory value of
Ref.~\cite{Deike2015} is converted with; Ref.~\cite{BZ2017} quotes $2\pi$ in its text. The damping removes
wave action at the rate $Q = \sum_\bk 2\gamma_kn_\bk$, computed like $P$, Eq.~\eqref{eq:P}. The forced band has
no nonlinear term and the modes below it stay at round-off, so no energy leaves at small $k$. The solver's
transfer diagnostic, the nonlinear rate of change of the quadratic energy inside $|\bk|\le R$, gives the
energy flux through $R$. In five rungs ($\hb = 4\times10^{-4}$, $512^2$--$2048^2$; $5\times10^{-4}$,
$1024^2$ and $2048^2$) the flux through $0.6k_*$ and through $k_s$ agree within $1\%$ and are
$0.95$--$0.98$ of the damping's loss $P$. The diagnostic carried a spurious term from the damped modes,
which offsets both fluxes equally. Rerun with the term removed (the dynamics are byte-identical), a $512^2$ rung
gives a flux through $k_s$ of $0.99\pm0.01$ of $P$, against $0.95$ before. The production rungs ran before
this correction, and $P$ is taken from the loss. The linear normal variable also carries
the bound (non-resonant) response to the free waves, at the same wavenumbers~\cite{ZhangPan2025}. We estimate its share of $n_k$ by the squared slope of
the waves that bind it, $\varepsilon_f^2\le10^{-3}$ for the forced waves and $\varepsilon^2 < 0.008$ for the free modes, and
have not removed it.

The kinetic equation admits a two-flux family in which the compensated spectrum depends on
$\omega_kQ/P$, with $Q$ the forward wave-action flux
[\onlinecite{Zakharov2010PS}, Eq.~(4.40); \onlinecite{ZakharovCascades}, Eq.~(23)].
For the ramp, $k_d=(P/Q)^2\simeq0.93k_*$ from $512^2$ onward, so
$\omega_kQ/P=(k_*/k_d)^{1/2}x$ gives the same collapse as $x$.

\paragraph{C. Fit sensitivity of $C$ and $b$.} Straight lines through the $4096^2$ rungs (unweighted least
squares in $k^4n_k/P^{1/3}$ against $x$, one point per shell; \texttt{kz\_constant.py}), over windows at least
$0.1$ wide in $x$. Over $0.37\le x\le0.60$ the three together give $C = 0.1983$ and $b = 0.847$, with an rms misfit
of $1.5\%$; windows centered in $0.42\le x\le0.55$, $0.1$ to $0.3$ wide, give $C = 0.194$--$0.200$ (mean $0.198$) and
$b = 0.82$--$0.86$. One by one, over $0.37\le x\le0.60$: $C = 0.1947$, $0.1963$ and $0.2038$, $b = 0.857$, $0.845$
and $0.840$ for $\hb = 4$, $3.2$ and $2\times10^{-4}$, $2.6\%$ and $0.8\%$ below and $3.4\%$ above the joint line.
The windows give for the two stronger rungs together intercepts $0.192$--$0.197$ (mean $0.195$) and slopes $b = 0.83$--$0.86$
(mean $0.85$) with an rms misfit of $0.9\%$, the scatter of the data, and for the $2\times10^{-4}$ rung
$0.196$--$0.212$ (mean $0.204$) and $b = 0.79$--$0.89$. The $2\times10^{-4}$ rung's $P$ is $6.8\%$ below that of
its $2048^2$ rung; with the $2048^2$ value its intercept would be $0.199$. At $2048^2$, over $0.37\le x\le0.60$, $C = 0.179$,
$0.198$, $0.201$, $0.206$ and $0.210$ for $\hb = 10$, $5$, $4$, $3.2$ and $2\times10^{-4}$; at $1024^2$,
$0.210$--$0.225$ across seven bands. Windows centered at $x = 0.25$--$0.35$ give $0.174$--$0.192$ on the three
$4096^2$ rungs, with larger misfit where the data bend, and a line over all resolved shells, $0.12\le x\le0.65$,
gives $0.189$--$0.193$. The forms fitted through the layer near the forcing: least squares in $\ln n_k$,
weighted equally per octave, over $14\le k\le0.4k_*$ unless stated; mean $\pm$ standard deviation over the eight
rungs at $2048^2$ and $4096^2$. The closure, Eq.~\eqref{eq:closure} with $k_d$ fitted
($0.53k_*$): $0.175\pm0.004$; with the exponent free: $0.180\pm0.002$; second
order: $0.175\pm0.005$; first order: $0.189\pm0.004$, and over $k\le0.15k_*$ and $k\le0.11k_*$: $0.182\pm0.004$
and $0.179$. Without extrapolation, $k^4n_k/P^{1/3}$ at $0.06$--$0.08k_*$: $0.152\pm0.003$.

The main uncertainty in $C$ is the extrapolation. Closer to the forcing, the measured spectrum
bends below the midrange line, and fits through that bend give $C\simeq0.18$.
Bound waves contribute a correction of a few percent (End Matter~B). So does the resolution drift if it stops on finer grids; if it continued at
its present rate, the level at fixed $k$ would extrapolate to $C\approx0.17$--$0.19$. At $512^2$, changing the sink alters $P$ by up
to a factor of $2.5$ with little change in the spectrum. The fine-grid estimate comes from the
ramp-damped ladders.

\paragraph{D. Breaking.} At $4096^2$, the accepted runs averaged $\varepsilon=0.084$, $0.081$ and $0.069$,
and the other two failed at $\varepsilon=0.089$ and $0.094$. Ref.~\cite{KPZ2019} gives a model
validity range of $\mu\lesssim0.09$, with $\mu$ the rms slope of the whole surface.
The free modes stayed $99\%$ coherent with the linear evolution in the event examined.
\emph{Times:} the $\hb = 5\times10^{-4}$ rung broke $3737$ time units after the
padding, the $10^{-3}$ rung after $11.3$; at $2048^2$ the $10^{-3}$ rung ran at $\varepsilon = 0.091$--$0.094$
for $4\times10^4$ time units. \emph{Restart:} rerun from the padded state, the $\hb = 10^{-3}$ rung
reproduces the energy and slope to all 17 digits and breaks within the same 25 steps. Nothing in the energy,
the rms or largest slope, or the spectrum warns of it until one step before. \emph{Growth:} at the site the
short-wave part of the field, $|\bk| > k_*/2$, doubles every step for about ten steps, and the local slope
grows from $0.36$ to $3.6$; it is $0.9$ six steps before the failure. \emph{Truncation diagnostic:} the
terms $G_j(\eta)\psi$, $j\le4$, of the Taylor series of the Dirichlet--Neumann operator in $\eta$~\cite{CraigSulem1993}; the ratio
$\|(G_3 + G_4)\psi\|/\|(G_0 + G_1 + G_2)\psi\|$ per $16^2$-point block is at most $0.9\%$ on stable
fields; at the site it is $1.0\%$, $7.8\%$ and $65\%$ six, four and three steps before breaking, and about
$10$ two steps before. It measures the retained series, not its distance from the full operator. \emph{Random phases:} $50$ copies of the state $0.3$ time units before
breaking, all phases redrawn, the moduli kept; their strongest peak of smoothed energy is $7.2\pm1.05$ times
the mean, against $10.15$ at the site (the $98$th percentile). They give $2.9\pm1.5$ strong spots
per field, compared with $3$--$4$ in the run. \emph{Cutoff:} padded to $8192^2$ at that state, the run breaks
sooner at the same site; padded at $t_0$, it breaks within $1.2$ time units elsewhere, as the newly opened
range grows from round-off. Damping the range above $410$ at the $2048^2$ rates holds the $4096^2$ run through
$t_0 + 2000$. \emph{Time step:} the $8192^2$ runs halve it with the cutoff; at fixed cutoff it was not
varied for this event.

\paragraph{E. Computational performance.} For the $\hb=3.2\times10^{-4}$ ladder, the $2048^2$
rung ran at about $18.8$ ms per step on one NVIDIA GH200 at the University at Buffalo's Center
for Computational Research. The $4096^2$ rung used eight B200 GPUs on two nodes; the $9.7$ ms
per step is the elapsed time per step over that production run. Each step evaluates the
nonlinear terms four times, for a total of $48$ double-precision two-dimensional Fourier transforms.
The GPU backend distributes the transforms with cuFFTMp.
AI tools assisted with the simulation and analysis code and with carrying out the runs
(see AI Use Disclosure).

\end{document}